\documentclass[aps,prb,reprint,superscriptaddress,longbibliography,floatfix]{revtex4-2}

\usepackage{amsmath}
\usepackage{amssymb}
\usepackage{bm}
\usepackage{graphicx}
\usepackage{booktabs}
\usepackage[colorlinks=true,allcolors=blue]{hyperref}
\hypersetup{
 pdftitle={Spin fluctuations and superconductive pairing of pyramid trilayer La4Ni3O8-delta under high pressure},
 pdfauthor={Shu-Hong Tang, Di Peng, Xian-Long Wang, Zhi Zeng, and Liang-Jian Zou}
}
\newcommand{\LNO}{\mathrm{La}_{4}\mathrm{Ni}_{3}\mathrm{O}_{8-\delta}}
\newcommand{\LNOsto}{\mathrm{La}_{4}\mathrm{Ni}_{3}\mathrm{O}_{8}}
\newcommand{\dx}{d_{x^{2}-y^{2}}}
\newcommand{\dz}{d_{z^{2}}}
\newcommand{\EF}{E_{\mathrm{F}}}
\newcommand{\kk}{\bm{k}}
\newcommand{\qq}{\bm{q}}

\begin{document}
\raggedbottom

\title{\texorpdfstring{Spin fluctuations and superconductive pairing of pyramid trilayer $\LNO$ underhigh pressures}{Spin fluctuations and superconductive pairing of pyramid trilayer La4Ni3O8-delta under high pressures}}

\author{Shu-Hong Tang}
\affiliation{Key Laboratory of Materials Physics, Institute of Solid State Physics, Hefei Institutes of Physical Science (HFIPS), Chinese Academy of Sciences, Hefei 230031, China}
\affiliation{Science Island Branch of Graduate School, University of Science and Technology of China, Hefei 230026, China}

\author{Di Peng}
\affiliation{Center for High Pressure Science and Technology Advanced Research, Shanghai 201203, China}
\affiliation{Shanghai Key Laboratory of Material Frontiers Research in Extreme Environments (MFree), Shanghai
Advanced Research in Physical Sciences (SHARPS), Shanghai 201203, China.}

\author{Xian-Long Wang}
\author{Zhi Zeng}
\affiliation{Key Laboratory of Materials Physics, Institute of Solid State Physics, Hefei Institutes of Physical Science (HFIPS), Chinese Academy of Sciences, Hefei 230031, China}

\author{Liang-Jian Zou}
\email{zou@theory.issp.ac.cn}
\affiliation{Key Laboratory of Materials Physics, Institute of Solid State Physics, Hefei Institutes of Physical Science (HFIPS), Chinese Academy of Sciences, Hefei 230031, China}
\affiliation{Science Island Branch of Graduate School, University of Science and Technology of China, Hefei 230026, China}

\date{Dec 31, 2026}

\begin{abstract}
A superconducting onset above 100~K was recently reported in pressurized trilayer $\LNOsto$ ({\it Wang, et al. arXiv}:2612.33008), but the pairing mechanism and gap symmetry remain unclear.
We apply the random phase approximation to three-band Wannier models derived from first principles.
At fixed lattice parameters and filling, the leading $\dx$ pairing eigenvalue is substantially larger in this structure with apical oxygen than in the square-planar. High hydrostatic pressure drives
apical oxygen shifting to outer NiO$_2$ plane, and the band saddle point toward the chemical potential and concentrates antiferromagnetic fluctuations on the outer planes, enhancing scattering between antinodes of opposite gap sign.
Shorter apical Ni--O bonds further strengthen superconductive pairing and may explain why the superconducting onset temperature greatly enhances with increasing pressure in $\LNOsto$.
\end{abstract}

\maketitle

\section{Introduction}
\label{sec:introduction}

\begingroup\linespread{0.94}\selectfont
Ambient-pressure superconductivity in bulk $(\mathrm{La}_{1-x}\mathrm{Pr}_x)_4\mathrm{Ni}_3\mathrm{O}_8$ and $(\mathrm{La}_{1-x}\mathrm{Y}_x)_4\mathrm{Ni}_3\mathrm{O}_8$ add a trilayer member to the nickelate family and provide a platform for studying unconventional pairing beyond the cuprates~\cite{Ahn2026}.
The 7--15~K onsets occur of these compounds in a narrow window near the boundary between a charge- and spin-stripe-ordered insulator and a correlated metal~\cite{Ahn2026,ZhangStripes}.
In the high-pressure phase of $\LNOsto$~\cite{Cheng2012}, Wang et al.~\cite{Wang2026} very recently reported a superconducting onset above 100~K.
Unlike doped infinite-layer $R\mathrm{NiO_2}$ and pressurized Ruddlesden--Popper nickelates, ambient-pressure $\LNOsto$ consists of square-planar $\mathrm{NiO_2}$ trilayers separated by fluorite-type La--$\mathrm{O_2}$--La blocks, with nominal $\mathrm{Ni}^{1.33+}$ ($3d^{8.67}$) and no charge-reservoir layer.
Under high pressure, the oxygens moves to apical sites, converting four-coordinate $\mathrm{NiO_4}$ squares into five-coordinate $\mathrm{NiO_5}$ square pyramids on the outer planes, while the inner Ni remains four-coordinate~\cite{Wang2026}.

The trilayer cuprate $\mathrm{Bi_2Sr_2Ca_2Cu_3O}_{10+\delta}$ (Bi-2223) is a close structural analogue of high-pressure $\LNOsto$.
In both compounds, two square-pyramidal outer layers flank a square-planar inner layer~\cite{Wang2026,Fujii2002}.
$\dx$ pairing is established in Bi-2223~\cite{Ideta2010,Luo2023} and predicted for square-planar $\LNOsto$~\cite{ZhangThreeBand}.
The $T_{\mathrm c}$ of Bi-2223, about 110~K, exceeds the ambient-pressure onsets in Pr- or Y-substituted $\LNOsto$~\cite{Ahn2026} by an order of magnitude and is comparable to the highest resistive onset in pressurized $\LNO$~\cite{Wang2026}.
In Bi-2223, excess oxygen in the BiO reservoir preferentially dopes the outer $\mathrm{CuO_2}$ planes.
In overdoped Bi-2223, the two predominantly outer-plane Fermi sheets and the predominantly inner-plane sheet have hole concentrations $p=0.37/0.22/0.08$ and gap maxima $\Delta=17/29/62$~meV, respectively~\cite{Luo2023}.
This supports a picture combining strong inner-plane pairing with high outer-plane phase stiffness~\cite{Luo2023}.
$\LNOsto$ lacks such a charge reservoir.
Pardo and Pickett~\cite{Pardo2010} noted that the short interlayer Ni--Ni distance at ambient pressure (3.25~\AA{} versus 3.93~\AA{} in plane) favors strong bonding within the trilayer.

Theoretical studies of $\LNOsto$ have focused on the ambient-pressure phase, in which Ni has square-planar coordination in all three layers.
Resonant x-ray scattering on $\LNOsto$ reveals a prominent role for Ni $\dx$ and in-plane O $2p_\sigma$ orbitals in charge order~\cite{Shen2023} and strong antiferromagnetic superexchange within the planes~\cite{Lin2021}.
Nica et al.~\cite{Nica2020} predicted dominant $\dx$ pairing in a $t$--$J$ model for square-planar trilayers.
Zhang et al.~\cite{ZhangThreeBand} found the same symmetry in a three-band model at a filling of 2.60 electrons per trilayer deduced from dynamical mean-field theory.
At the nominal filling of two electrons per trilayer, variational Monte Carlo calculations place $\LNOsto$ near the boundary of the $d$-wave superconducting phase~\cite{WangVMC2026}.
The electronic structures, pairing strength, gap symmetry of pairing wavefunction and their relationship in the high-pressure phase with $\mathrm{NiO_5}$ pyramids remain unclear.

In $\LNOsto$, apical Ni--O bonds form under pressure without changing the nominal Ni valence. The rise in resistive onset temperature with pressure~\cite{Wang2026} also motivates a study of how pairing depends on the apical Ni--O distance.
In this {\it Paper}, we examine how apical oxygen modifies the Fermi surface and spin fluctuations on each plane and how these changes affect pairing strength and symmetry. The rest of this paper is organized as follows:
in Sec.~\ref{sec:results} we compare the electronic structures of stoichiometric $\LNOsto$ at ambient pressure and 40~GPa using first-principles calculations.
At fixed lattice parameters and filling, we compare planar and pyramidal coordination and vary the apical Ni--O distance.
We use three-band Wannier models and the random phase approximation to calculate the spin susceptibility, pairing eigenvalues, and gap functions.
Section~\ref{sec:conclusion} compares the layer dependence of the gap with that in Bi-2223 and summarizes our conclusions.
Appendices~\ref{sec:methods}--\ref{sec:filter} describe the calculations.
\par\endgroup

\section{Results}
\label{sec:results}

\begin{figure}[!ht]
  \centering
  \includegraphics[width=\columnwidth]{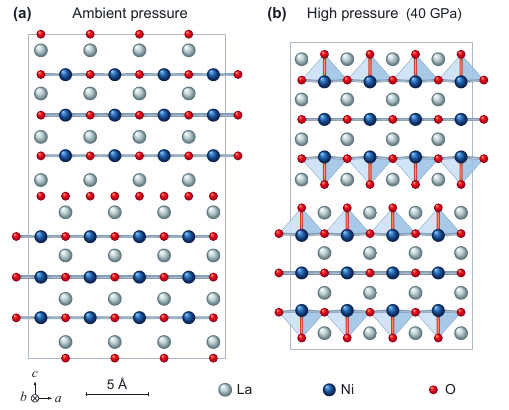}
  \caption{Crystal structures of $\LNOsto$ in the (a) AP and (b) HP phases, viewed along $[010]$ at the same scale. In the AP phase, the $4d$ oxygen sites that project onto the outer Ni axes are displaced by $b/2$ along the viewing direction. In the HP phase, red bonds connect the outer Ni sites to their apical oxygen atoms.}
  \label{fig:crystal-structure}
\end{figure}

At room temperature, Wang et al.~\cite{Wang2026} observed the onset of the transition from the ambient-pressure (AP) phase to the high-pressure (HP) phase near 21.6~GPa by synchrotron x-ray diffraction.
We use their AP structure and their single-crystal refinement of the HP phase at 40~GPa.
The transition preserves the tetragonal space group $I4/mmm$, oxygen content, and nominal average Ni valence of $+4/3$.
As shown in Figs.~\ref{fig:crystal-structure}a and~\ref{fig:crystal-structure}b, the two phases differ in the position of the interlayer oxygen relative to the outer Ni sites.
In the AP phase, oxygen occupies off-axis $4d$ sites in the fluorite-like $\mathrm{La_2O_2}$ block, leaving all Ni sites square planar.
In the HP phase, oxygen moves to axial $4e$ sites and forms $2.22$-\AA{} apical Ni--O bonds.
The outer $\mathrm{NiO_4}$ squares become outward-facing $\mathrm{NiO_5}$ pyramids, while the inner Ni sites remain square planar.

\begin{figure}[!ht]
  \centering
  \includegraphics[width=\columnwidth]{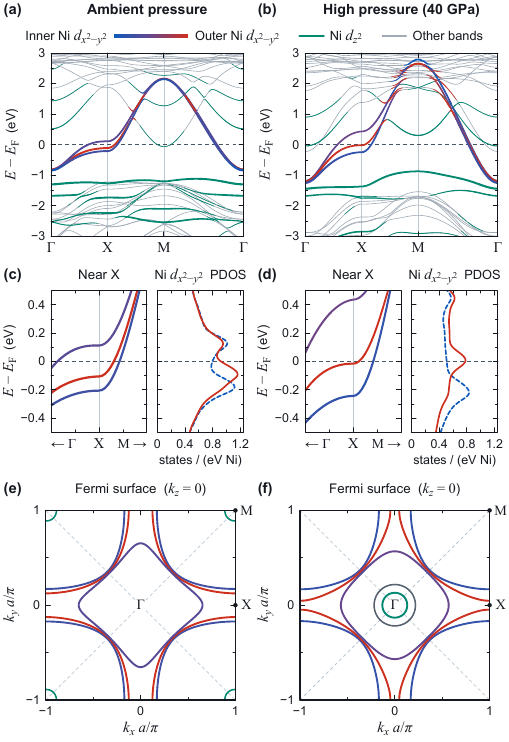}
  \caption{Electronic structure of $\LNOsto$ at ambient pressure (left)
  and 40~GPa (right). (a),(b) Bands at $k_z=0$, with line widths
  indicating Ni $e_g$ weight. Blue to red denotes increasing outer-plane
  character of the Ni $\dx$ states. Green denotes Ni $\dz$ character.
  (c),(d) Dispersion within $0.4\pi/a$ of X and Ni $\dx$ projected density of states
  (PDOS) per inner (dashed blue) and outer (solid red) Ni.
  (e),(f) Fermi contours at $k_z=0$ with the same orbital colors.
  X and M denote $(\pi/a,0)$ and $(\pi/a,\pi/a)$, respectively.
  Energies are relative to the Fermi level of each phase.}
  \label{fig:dftu-electronic-structure}
\end{figure}

To assess the effect of coordination, we used first-principles DFT$+U$ to calculate the bands, orbital-resolved densities of states, and Fermi surfaces of both phases.
Details are given in Appendix~\ref{sec:methods}.
As shown in Figs.~\ref{fig:dftu-electronic-structure}a and~\ref{fig:dftu-electronic-structure}b, pressure more than doubles the splitting of the three Ni $\dx$ bands at X.
The upper and lower branches lie 0.32~eV apart at ambient pressure and 0.68~eV apart at 40~GPa.
At $k_z=0$, the two outer $\dx$ orbitals enter the middle branch with amplitudes $A$ and $-A$.
By symmetry both have the same hopping $t$ to the inner plane.
Their contributions cancel, $tA+t(-A)=0$.
As shown in Fig.~\ref{fig:dftu-electronic-structure}a, the middle branch near X is pure red, indicating exclusively outer-plane Ni $\dx$ weight.
Its energy tracks their response to apical oxygen.

As shown in Figs.~\ref{fig:dftu-electronic-structure}c and~\ref{fig:dftu-electronic-structure}d, this band bends downward from X toward $\Gamma$ and upward toward M, forming an in-plane saddle point, or {\it van Hove} singularity, at X.
Its energy at X rises from $-106$ to $-16$~meV relative to the Fermi level $\EF$.
The associated peak in the outer-plane $\dx$ density of states approaches $\EF$, while the occupied peak on the inner plane shifts to higher binding energy.
At 40~GPa the $\dx$ density of states at $\EF$ per outer Ni exceeds that per inner Ni by about 50\%.
From Figs.~\ref{fig:dftu-electronic-structure}e and~\ref{fig:dftu-electronic-structure}f, one finds that the electron pocket at M in the $k_z=0$ plane disappears under pressure.
Two electron pockets emerge around $\Gamma$.
The smaller pocket has appreciable Ni $\dz$ character, whereas the larger one has little Ni $e_g$ weight.
Under pressure the outer-plane Fermi crossing moves toward X along X--M, while its neighbor toward M barely shifts.
The magnitude of the $\dx$ form factor $[\cos(k_xa)-\cos(k_ya)]/2$ peaks precisely at X.
We next examine how this shift affects superconducting pairing.

We calculate the pairing eigenvalues and gaps for each symmetry using three-band Wannier models and the random phase approximation (RPA).
Appendices~\ref{sec:wannier} and~\ref{sec:rpa} detail the procedure.
We constructed the square-planar control by moving only the two apical O atoms per trilayer from $4e$ to $4d$ in the HP structure, leaving the oxygen content and the 40~GPa lattice parameters unchanged.
A direct AP--HP comparison would also include the effects of lattice compression on the bandwidth $W$ and relative interaction strength $U/W$.
Comparing the two coordinations at the same lattice parameters and $U$ isolates the effect of apical oxygen on pairing.

\begin{figure}[!ht]
  \centering
  \includegraphics[width=\columnwidth]{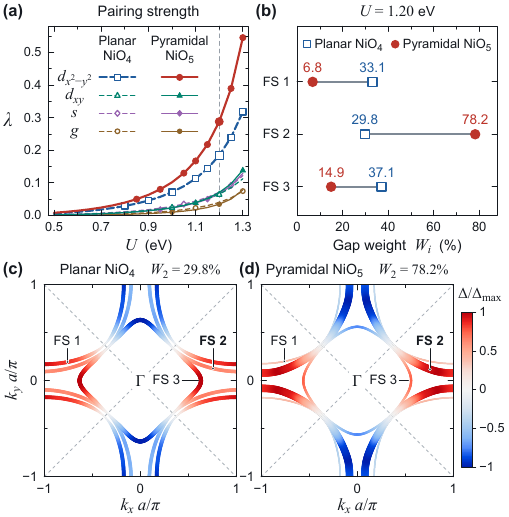}
  \caption{Effect of apical coordination at fixed 40~GPa lattice parameters and three-band filling $n=2$.
  (a) RPA pairing eigenvalues versus $U$ for planar $\mathrm{NiO_4}$ (open symbols, dashed lines) and pyramidal $\mathrm{NiO_5}$ (filled symbols, solid lines).
  The vertical line marks $U=1.20$~eV, used in (b)--(d).
  (b) Fraction $W_i$ of the integrated $\dx$ gap norm on sheet $i$ of the three-dimensional Fermi surface.
  (c),(d) Signed gap at $k_z=\pi/(2c)$, normalized by the maximum absolute gap on the full Fermi surface of each structure.
  Line widths increase with $W_i$ and taper near the nodes.}
  \label{fig:oxygen-pairing}
\end{figure}

As shown in Fig.~\ref{fig:oxygen-pairing}a, $\dx$ pairing dominates in both structures throughout the range of on-site repulsion $U$.
The enhancement due to apical oxygen grows with $U$.
At $U=1.20$~eV, apical oxygen raises the leading pairing eigenvalue $\lambda$ by 56\%, from 0.184 to 0.288, while the $s$, $d_{xy}$, and $g$ eigenvalues change little.
As shown in Fig.~\ref{fig:oxygen-pairing}b, the three sheets carry comparable gap weights in the planar control.
The middle band forms FS2, which derives primarily from the two outer planes.
Apical oxygen raises the gap weight on FS2 from 29.8\% to 78.2\%.
As shown in Figs.~\ref{fig:oxygen-pairing}c and~\ref{fig:oxygen-pairing}d, the largest gaps shift to the antinodes of FS2, while the diagonal nodes and the sign reversal between adjacent antinodes persist.

\begin{figure}[!ht]
  \centering
  \includegraphics[width=\columnwidth]{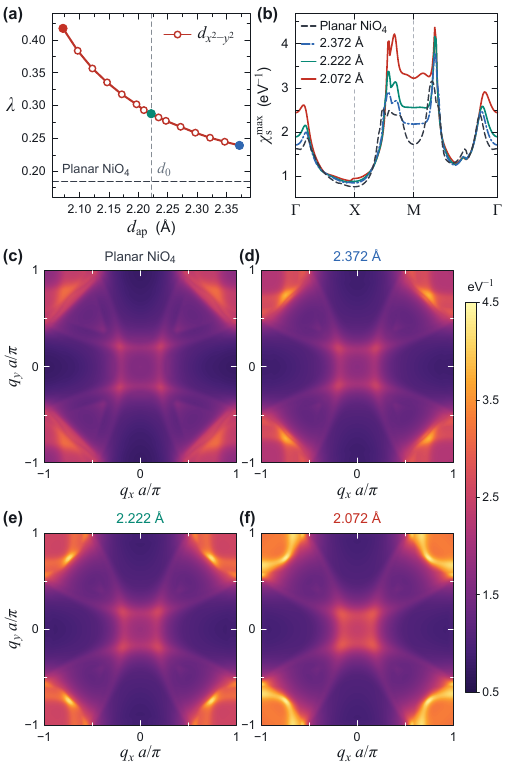}
  \caption{Apical bond length, pairing, and spin fluctuations at $n=2$ and $U=1.20$~eV.
  (a) Leading $\dx$ pairing eigenvalue at 15 apical Ni--O distances.
  The vertical and horizontal dashed lines mark the experimental distance $d_0$ and the planar value of $\lambda$, respectively. Filled circles indicate the distances in (b).
  (b) Largest eigenvalue $\chi_s^{\max}(\qq)$ of the static spin susceptibility along $\Gamma$--X--M--$\Gamma$ at $q_z=0$.
  (c)--(f) Momentum maps at $q_z=0$ on a common color scale.
  The maxima for 2.222 and 2.072~\AA{} lie slightly off the M--$\Gamma$ line.}
  \label{fig:apical-bond-pairing}
\end{figure}

To determine how sensitive the pairing enhancement is to the apical Ni--O distance $d_{\mathrm{ap}}$, we displace the two apical O atoms symmetrically along $c$.
We keep the HP lattice and all other atoms fixed.
For each distance we repeat the self-consistent nonmagnetic DFT calculation using PBE, construct a three-band Wannier model from the resulting bands, and calculate the spin susceptibility and pairing eigenvalues within RPA.
Appendices~\ref{sec:wannier} and~\ref{sec:rpa} give the computational details.
As shown in Fig.~\ref{fig:apical-bond-pairing}a, $\dx$ pairing strengthens monotonically as the bond shortens.
Even at the longest distance of 2.372~\AA{}, $\lambda$ exceeds the planar value by 30\%.
The response is asymmetric about the experimental distance $d_0=2.222$~\AA{}.
Shortening the bond by 0.150~\AA{} raises $\lambda$ by 45\%, whereas lengthening it by the same amount lowers $\lambda$ by 17\%.

As shown in Fig.~\ref{fig:apical-bond-pairing}b, apical coordination enhances the spin response near M.
On shortening the bond from $d_0$, the response grows strongly along X--M, while the sharp peak along M--$\Gamma$ changes little.
As shown in Figs.~\ref{fig:apical-bond-pairing}c through~\ref{fig:apical-bond-pairing}f, the regions of strong spin fluctuations spread around the zone corners.
For a contraction of 0.150~\AA{} from $d_0$, the change in the spin-fluctuation part of the pairing vertex accounts for about two thirds of the increase in $\lambda$, as detailed in Appendix~\ref{sec:rpa}.

Wang et al.~\cite{Wang2026} observed a rise in the resistive onset temperature $T_{\mathrm c}^{\mathrm{onset}}$ from about 70~K at 28.8~GPa to 116.5~K at 68.2~GPa in the same crystal.
Their diffraction data also show that the $c$ axis contracts with increasing pressure in the HP phase.
If this contraction shortens the apical Ni--O bond, the enhanced spin response near M shown in Fig.~\ref{fig:apical-bond-pairing} could strengthen $\dx$ pairing and contribute to the rise in $T_{\mathrm c}^{\mathrm{onset}}$.

\begin{figure}[!ht]
  \centering
  \includegraphics[width=\columnwidth]{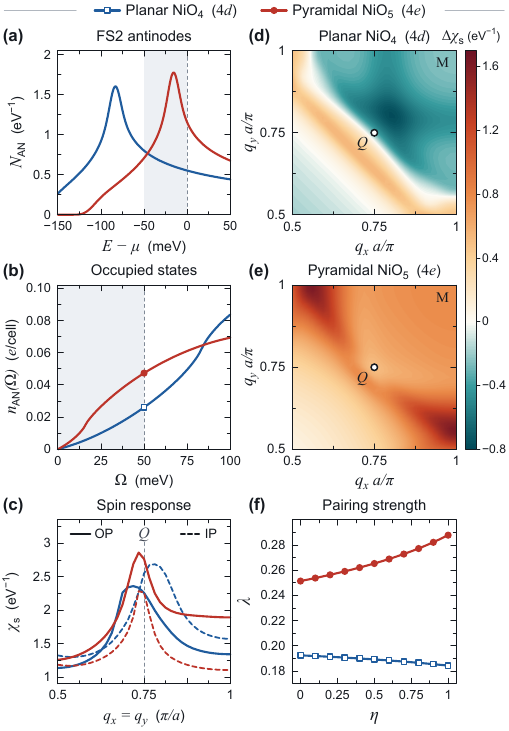}
  \caption{Antinodal states, spin response, and pairing.
(a) Outer-plane antinodal density of states of band 2.
(b) Electron count from $\mu-\Omega$ to $\mu$ for both spins and outer planes.
Shading marks the 50~meV window.
(c) Static spin susceptibility per outer (OP) and inner (IP) plane along the diagonal.
(d), (e) $\Delta\chi_s=\chi_{\mathrm{OP}}-\chi_{\mathrm{IP}}$ near M for $4d$ and $4e$, respectively.
Panels (c)--(f) use $n=2$ and $U=1.20$~eV. In (c)--(e), $q_z=0$ and circles mark $\mathbf{Q}$.
(f) $\dx$ eigenvalue versus the retained fraction $\eta$ in Eq.~(\ref{eq:filter}) at fixed Fermi surface.}
  \label{fig:mechanism}
\end{figure}

Why does apical oxygen enhance pairing most strongly on FS2?
We compare $4d$ and $4e$ at fixed lattice parameters.
As shown in Fig.~\ref{fig:mechanism}a, the outer-plane peak is closer to $\mu$ in $4e$, with the saddle at X only 16~meV below $\mu$ compared with 85~meV in $4d$.
We choose a 50~meV window below $\mu$ to include the $4e$ saddle but exclude the $4d$ saddle.
As shown in Fig.~\ref{fig:mechanism}b, the outer-plane antinodal electron count $n_{\mathrm{AN}}$ in this window is about 80\% higher in $4e$ than in $4d$.
The total occupation of each outer-plane Wannier orbital rises by only 2\%.
These states lie near the $\dx$ gap maxima on FS2.
This opens up phase space for low-energy particle-hole excitations that can enhance pair scattering between antinodes.

Do the spin fluctuations mediating this scattering also favor the outer planes?
The diagonal of $\chi_s$ gives the layer responses.
We use $\chi_{\mathrm{IP}}$ for the inner plane and $\chi_{\mathrm{OP}}$ for the outer-plane average.
As shown in Fig.~\ref{fig:mechanism}c, apical oxygen enhances $\chi_{\mathrm{OP}}$ and suppresses $\chi_{\mathrm{IP}}$ at $\mathbf{Q}=(0.75,0.75,0)\pi/a$.
The outer planes' share of the leading spin mode at $\mathbf{Q}$ rises from 30\% to 73\%.
Figures~\ref{fig:mechanism}d and~\ref{fig:mechanism}e show $\chi_{\mathrm{OP}}-\chi_{\mathrm{IP}}$ near M.
Teal marks a stronger inner-plane response and orange a stronger outer-plane response.
The inner plane dominates near the $4d$ peak along the diagonal, whereas the outer planes dominate the entire $4e$ map.
This shift couples antiferromagnetic fluctuations more strongly to FS2.
Momentum transfers near M connect antinodes of opposite gap sign, so the enhanced repulsion favors $\dx$ pairing.

To test how these states affect pairing via spin fluctuations, we fix each structure's Fermi surface and filling.
We vary the antinodal contribution $\chi^0_{\mathrm{AN}}$ to the bare particle-hole response $\chi^0$.
Both states must lie near the antinodes of band 2 and within 100~meV of $\mu$.
The modified response and spin part of the pairing vertex at each momentum transfer are
\begin{equation}
  \begin{aligned}
    \chi^0_\eta&=\chi^0-(1-\eta)\chi^0_{\mathrm{AN}},\\
    V^{\mathrm{spin}}_\eta&=\frac{3}{2}U^2\chi_{s,\eta}=\frac{3}{2}U^2(I-U\chi^0_\eta)^{-1}\chi^0_\eta.
  \end{aligned}
  \label{eq:filter}
\end{equation}
Here $\chi_{s,\eta}$ is the spin susceptibility and $\eta$ is the retained fraction on the horizontal axis of Fig.~\ref{fig:mechanism}f.
We exclude the selected transitions at $\eta=0$ and restore them fully at $\eta=1$.
For each $\eta$ we recompute the spin and charge responses and solve the gap equation for $\lambda$, the $\dx$ eigenvalue on the vertical axis.

Figure~\ref{fig:mechanism}f shows that restoring these transitions raises $\lambda$ in $4e$ but lowers it slightly in $4d$.
The difference grows from 0.0589 to 0.1035.
The spin term drives both shifts, as shown in Appendix~\ref{sec:filter}.
In $4e$, the gain within FS2 outweighs losses involving other sheets.
Only in $4e$ do antinodal transitions favor pairing.

\section{Discussion and conclusions}
\label{sec:conclusion}

As in the cuprates, the $\dx$-symmetric gap in $\LNOsto$ vanishes along the zone diagonals and changes sign between adjacent antinodes.
In both our model and spin-fluctuation models of the cuprates~\cite{Scalapino2012}, antiferromagnetic scattering between these antinodes favors superconductive pairing.
Apical oxygen strengthens the pairing channel at fixed filling.
With two electrons in three Wannier orbitals, both structures remain one third of a hole per Ni below half filling, the nominal $3d^9$ reference for parent cuprates.

The largest gap occurs on different planes in $\LNOsto$ and the trilayer cuprate Bi-2223.
In Bi-2223, photoemission finds a larger gap on the underdoped inner plane than on the more hole-doped outer planes~\cite{Ideta2010,Luo2023}.
In high-pressure $\LNOsto$, the outer orbitals likewise have lower occupancies than the inner orbital, 0.645 versus 0.710.
Yet our calculated gap peaks on FS2, the sheet dominated by the outer planes.
Although the inner plane is closer to half filling, the antinodal states couple more strongly to antiferromagnetic fluctuations on the outer planes.

In summary, we find that through driving oxygen into apical sites and leading to {\it van Hove} singularity, high pressure enhances $\dx$ pairing in trilayer $\LNOsto$.
At fixed lattice parameters and filling, apical oxygen concentrates low-energy antinodal states and antiferromagnetic fluctuations on the outer planes, shifting the largest gap to FS2.
The monotonic increase in pairing strength as the apical Ni--O bond shortens may address why the superconducting onset temperature rises with pressure in the HP phase of $\LNOsto$.

\appendix
\section{Electronic structure calculations}
\label{sec:methods}

We used the experimental structures of Wang et al.~\cite{Wang2026} with full oxygen occupancy.
The AP and 40~GPa HP lattice parameters $(a,c)$ are $(3.9708,26.1057)$ and $(3.6691,24.7420)$~\AA{}, respectively.
We calculated the nonmagnetic DFT$+U$ electronic structures in \textsc{WIEN2k}~\cite{Blaha2020} using the PBE functional~\cite{PBE}.
We applied a rotationally invariant Hubbard correction~\cite{Liechtenstein1995} to all Ni $3d$ shells with $U=4.75$~eV and $J=0.68$~eV~\cite{Pardo2010,Botana2016} and used the fully localized limit for double counting~\cite{Czyzyk1994}.
We set $R_{\mathrm{MT}}^{\min}K_{\max}=8$ and neglected spin--orbit coupling.
We determined $\EF$ separately for each phase by tetrahedron integration on a $\Gamma$-centered $16^3$ mesh.
The projected densities of states in Fig.~\ref{fig:dftu-electronic-structure} include both spins and a Gaussian broadening of 30~meV (standard deviation).

\section{Three-band Wannier Hamiltonians}
\label{sec:wannier}

For the planar control and all 15 bond lengths, we fixed the 40~GPa lattice and all atoms except the two apical oxygens, without relaxation.
The pairing models use nonmagnetic PBE bands without a Hubbard correction.
We used a $16^3$ mesh for self-consistency and a $24^3$ mesh to determine $\EF$.
Using \textsc{wien2wannier}~\cite{Kunes2010} and \textsc{Wannier90}~\cite{Pizzi2020}, we constructed one maximally localized Ni $\dx$ Wannier orbital per plane on a $16\times16\times2$ primitive-cell mesh.
The outer and frozen windows~\cite{Souza2001} were $[-1.50,2.95]$ and $[-0.50,0.60]$~eV relative to $\EF$.
We symmetrized the Hamiltonian under $D_{4h}$, retained all hoppings, and labeled FS1--FS3 by increasing band energy at each $\kk$.
The additional pockets near $\Gamma$ lie outside this subspace.

\section{Spin response and singlet pairing}
\label{sec:rpa}

At $\beta=60$~eV$^{-1}$ we adjusted $\mu$ separately for each structure to fix the three-band filling at $n=2$ electrons per trilayer, including both spins.
The layer-independent repulsion $U$ is distinct from the DFT$+U$ parameter.
We used $U=0.50$--$1.30$~eV for the two coordinations and $1.20$~eV for the bond scan.

We evaluated the bare static particle-hole response $\chi^0(\qq)$ on a $128\times128\times12$ momentum grid by summing over a $256\times256\times12$ $\kk$ mesh.
TRIQS/TPRF~\cite{Parcollet2015,TPRF} gives the RPA responses $\chi_{s,c}=(I\mp U\chi^0)^{-1}\chi^0$, with the minus sign for spin and the plus sign for charge.
At each $\qq$, $\chi_s^{\max}$ is the largest eigenvalue of the three-layer spin susceptibility matrix.
The static singlet vertex is~\cite{Graser2009}
\begin{equation}
  V=UI+\frac{U^2}{2}(3\chi_s-\chi_c).
  \label{eq:vertex}
\end{equation}
We divided the three Fermi sheets into 6912 patches on 12 $k_z$ slices.
Projecting $V(\kk_i-\kk_j)$ onto time-reversed pairs with the layer amplitudes at patches $i$ and $j$ gives the scattering matrix $\Gamma_{ij}$.
We solve the linearized gap equation
\begin{equation}
  -\sum_j\Gamma_{ij}w_j\Delta_j=\lambda\Delta_i,
  \label{eq:gap}
\end{equation}
where $w_j$ is proportional to the in-plane arc length divided by the in-plane Fermi velocity at patch $j$.
We take the largest $\lambda$ in each symmetry channel and normalize $\sum_i w_i\lvert\Delta_i\rvert^2=1$.
Restricting this sum to one sheet gives its gap weight.

To separate the effects of bond shortening, we independently replaced the Fermi-surface data, spin term, and remaining vertex terms by their short-bond values.
We solved the gap equation for all eight combinations and averaged each contribution over the six orders of substitution.

\section{Antinodal contributions to pairing}
\label{sec:filter}

We define the antinodal regions by $\lvert\cos(k_xa)-\cos(k_ya)\rvert/2\geq0.8$.
For band 2, let $\xi_{\kk}=\varepsilon_{2\kk}-\mu$ and let $p_{\kk}$ denote the combined weight of both outer planes.
The antinodal electron count per primitive cell is
\begin{equation}
  n_{\mathrm{AN}}(\Omega)=\frac{2}{N_k}\sum_{\kk\in\mathcal{A}_{\Omega}}p_{\kk}f(\xi_{\kk}),
  \label{eq:nant}
\end{equation}
where $\mathcal{A}_{\Omega}$ selects antinodal states with $-\Omega\leq\xi_{\kk}\leq0$, $f$ is the Fermi function, and the factor of two counts spin.
We integrated on a $1536\times1536\times20$ grid and applied 5~meV Gaussian broadening only to the antinodal density of states.
The squared moduli of the two outer components of the normalized leading eigenvector of $\chi_s$ give the outer-plane weights.

In Eq.~(\ref{eq:filter}) we keep the Fermi velocities, layer projections, and patch weights fixed as $\eta$ varies.
At each $\eta$, we project the spin part of the pairing kernel onto the normalized gap of the full kernel.
In both structures, the change in this term from $\eta=0$ to 1 agrees with the full change in $\lambda$ to within $0.001$.
Restricting both scattering states to FS2 isolates the contribution from scattering within that sheet.

\interlinepenalty=10000
\bibliography{main}

\end{document}